\RequirePackage{fix-cm}
\documentclass[AMA,STIX2COL]{MRM}
\makeatletter
\let\@unusedoptionlist\@empty
\let\MRMorigoutputpage\@outputpage
\def\@outputpage{\hfuzz=400pt\MRMorigoutputpage}
\makeatother

\usepackage{widetext}
\usepackage[numbers,super]{NJDnatbib}
\input{shortcuts}

\usepackage{graphicx}
\usepackage{amsmath}
\usepackage{amssymb}

\newif\ifshowchanges
\showchangesfalse
\definecolor{revdel}{RGB}{200,0,0}
\definecolor{revadd}{RGB}{0,130,60}
\ifshowchanges
  \newcommand{\del}[1]{{\color{revdel}\sout{#1}}\,}
  
  \usepackage{xpatch}
  \makeatletter
  \xpatchcmd{\abstract}{\baselineskip15pt}{\baselineskip10.5pt}{}%
    {\PackageWarning{revmarkup}{Could not tighten the abstract for the WIP build}}
  \g@addto@macro\abstractfont{\fontsize{8.5}{10.5}\selectfont}
  \makeatother
\else
  \newcommand{\del}[1]{}
  
\fi

\renewcommand{\orcidheadfont}{\normalfont\rmfamily\fontsize{10}{13}\bfseries\selectfont}
\AtBeginDocument{%
  \hbadness=10000
  \vbadness=10000
  \hfuzz=400pt
  \vfuzz=35pt
}

\articletype{}%
\historydates{} % suppress Received/Revised/Accepted header
\doiheadtext{} % suppress DOI line
\received{}
\revised{}
\accepted{}

\begin{document}
\setcitestyle{numbers,square,comma,compress} % nicer citation format
%------------------------------------------------------------------ header ----
\title{Spatially Varying Subspace Reconstruction for bSSFP MR Fingerprinting at 0.55~T}

\author[1]{Mengze Gao$\dagger$}{}
\author[2]{Yonatan Urman$\dagger$}{}
\author[3]{Nan Wang}{}
\author[3]{Congyu Liao}{}
\author[3]{Yang Yang}{}
\author[1]{Xiaozhi Cao*}{}
\author[1,2]{Kawin Setsompop}{}

\authormark{GAO \textsc{et al}}

\address[1]{\orgdiv{Radiology}, \orgname{Stanford University}, \orgaddress{\state{California}, \country{USA}}}

\address[2]{\orgdiv{Electrical Engineering}, \orgname{Stanford University}, \orgaddress{\state{California}, \country{USA}}}

\address[3]{\orgdiv{Radiology}, \orgname{University of California San Francisco, San Francisco}, \orgaddress{\state{California}, \country{USA}}}

\corres{$\dagger$These authors contributed equally to this work.\\
*Corresponding author.\ \email{xiaozhic@stanford.edu}}

\finfo{This work was supported by National Institutes of Health (R01EB033206, R01HD114719, R01MH116173).}

%TC:ignore  
\abstract[Abstract]{%
\hyphenpenalty=10000\relax\exhyphenpenalty=10000\relax
\textbf{Purpose:} Balanced steady-state free precession (bSSFP) magnetic resonance fingerprinting (MRF) is advantageous at low field because of its high SNR efficiency. However, its signal evolution is highly sensitive to $B_0$ variations. This limits dictionary compressibility in subspace reconstruction, a commonly used MRF reconstruction approach. We propose a spatially varying model that assigns each voxel its own subspace based on an approximate $B_0$ estimate, improving signal compressibility and reconstruction conditioning.

\textbf{Methods:} A global subspace was derived via singular value decomposition of the complete signal dictionary. Subsequently, voxel-specific subspaces were constructed based on the local $B_0$ obtained from a $B_0$ map. Shared global subspace coordinates facilitate computationally efficient forward model encoding and enable locally low-rank regularization. The method was validated through numerical simulations and retrospectively undersampled reconstructions of 2D and 3D \textit{in vivo} brain datasets at 0.55~T.

\textbf{Results:} The spatially varying subspace preserved dictionary energy comparably to the 25-basis global subspace with only 7--19 basis functions per voxel, and reduced $T_1$ and $T_2$ errors in simulations at all acceleration factors. In 2D \textit{in vivo} experiments, it achieved twice the undersampling factor of the global subspace reconstruction at comparable accuracy, and in 3D it reduced volume $T_1$ and $T_2$ errors at $R{=}4$ by 26.2\% and 35.8\%, respectively.

\textbf{Conclusion:} The spatially varying subspace model compactly represents the signal throughout the volume while preserving computational efficiency. Its improved reconstruction conditioning yields more accurate $T_1$ and $T_2$ quantification for bSSFP-MRF at low field.\par\vspace*{6pt}}

\keywords{MR fingerprinting, balanced SSFP, subspace reconstruction, spatially varying subspace, low-field MRI, locally low-rank \vspace{-1em}}

\wordcount{3180\vspace{-9em}}
%TC:endignore

\begingroup
\hfuzz=400pt
\maketitle
\endgroup
\clearpage

%============================================================== Introduction ==
\section{Introduction}

Magnetic resonance fingerprinting (MRF)~\cite{ma2013mrf} is a quantitative imaging technique that simultaneously estimates multiple tissue parameters from transient signal evolutions, which are generated by a series of excitations with varying parameters, such as flip angle (FA) and repetition time (TR). Each combination of tissue parameters produces a distinct signal evolution, or ``fingerprint''. Parameter maps are obtained by matching the measured signal at each voxel to the closest entry of a dictionary precomputed by Bloch simulations over the expected parameter range.

Accelerated MRF acquisitions undersample each time point, making the reconstruction problem ill-posed~\cite{davies2014csmrf}. By leveraging the temporal redundancy of the dictionary, signal evolutions can be accurately approximated within a low-dimensional subspace, commonly obtained from a singular value decomposition (SVD) of the dictionary~\cite{mcgivney2014svd}. Conventional subspace reconstruction therefore recovers a small number of subspace coefficients rather than the full time series, which reduces the number of unknowns and improves both the conditioning of the inverse problem and the computational efficiency~\cite{Z-P2007psf,zhao2018lowrank,asslander2018admm}.

Balanced steady-state free precession (bSSFP) sequences are advantageous in low-field MRF because of their high signal-to-noise ratio (SNR) efficiency~\cite{bieri2013bssfp}, and have been used to estimate $T_1$, $T_2$, proton density, and $B_0$ maps~\cite{ma2013mrf}. However, the periodic off-resonance phase accrued at each TR markedly increases the signal variability~\cite{asslander2017pssfp,charlie2019qrfmrf}. To accurately represent the signal evolution, the dictionary must cover the entire $B_0$ range present across the imaging volume, substantially increasing the required subspace rank~\cite{hengfa2022dae}. Whereas 4--6 coefficients typically suffice for fast imaging with steady-state precession (FISP) MRF sequences~\cite{jiang2015fisp}, the number of subspace dimensions necessary for bSSFP MRF exceeds 20 and further increases as the $B_0$ range broadens~\cite{rizzo2025bssfp}. The inclusion of these additional bases expand the number of unknown parameters, thereby introducing a trade-off between the expressive capacity of the subspace model and the conditioning of the inverse problem~\cite{haldar2010psf}.

This trade-off can be avoided by utilizing the spatial structure of the $B_0$ map, which can be obtained directly from the MRF data or from a rapid calibration scan~\cite{safe,cao2022spi}. At low field, $B_0$ varies smoothly in space and spans a narrow range within each voxel. Given a $B_0$ estimate, the signal at each voxel can therefore be represented by only the dictionary entries near its off-resonance frequency, which requires a substantially lower-rank local subspace. By allowing the subspace to vary spatially across the imaging volume, this method effectively addresses the trade-off: each voxel employs a low-rank subspace, while together they cover the full $B_0$ range within the imaging volume.

Spatially varying temporal models have recently been proposed for dynamic MRI by estimating the model based on data-specific calibration regions~\cite{lobos2026stm}. Here, the spatially varying subspaces are instead derived from the MRF dictionary itself with an initial self-estimated $B_0$ map. The contributions of this work are as follows:
\begin{enumerate}
    \item We developed a computationally efficient low-rank reconstruction framework accommodating a spatially varying temporal subspace.
    \item We showed that, for bSSFP MRF, this formulation yields a more compact low-rank model and enhanced regularized reconstruction compared with the conventional global subspace method.
    \item We validated the approach using a simulated 3D brain phantom and 2D and 3D \textit{in vivo} datasets at 0.55~T, showing improved reconstruction of the retrospectively undersampled data.
\end{enumerate}

%===================================================================== Theory ==
\section{Theory}

\subsection{MRF Subspace Reconstruction}
Let $\bD\in\C^{N_a\times T}$ denote the MRF dictionary, obtained by Bloch simulation of the $T$-point signal evolution over $N_a$ tissue atoms (where $N_a$ typically covers expected $T_1$, $T_2$ values and any other parameters influencing signal dynamics).

Let $\bx\in\C^{T \times S}$ denote the acquired image time series, where $S$ is the number of spatial locations in the volume.

A conventional subspace model approximates $\bx$ by a small set of coefficient images,
\begin{equation}
\bx=\bPhi \bc,
\label{eq:subspace_model}
\end{equation}
where the columns of $\bPhi\in\C^{T \times K_g}$ are the leading $K_g$ right singular vectors of $\bD$ ($K_g \ll T$), forming an orthonormal temporal basis, and $\bc\in\C^{K_g \times S}$ holds the corresponding coefficient images. The coefficients are recovered by solving
\begin{equation}
\argmin{\bc}\ \tfrac{1}{2}\Fnorm{\bcF_u\bS\,\bPhi \bc - \by}^2+\lambda \cR(\bc),
\label{eq:global_recon}
\end{equation}
where $\bS$ denotes the coil sensitivity maps, $\bcF_u$ is the undersampled nonuniform Fourier transform operator~\cite{fessler2003nufft}, $\by$ represents the acquired multichannel data, and $\cR$ is a regularizer.

Evaluating \eqref{eq:global_recon} directly requires synthesizing the full time series $\bPhi\bc$ and applying the Fourier operator to each of the $T$ temporal frames for each of the $C$ receive coils, resulting in $C\cdot T$ transforms per iteration, with $T$ on the order of $10^3$ for a typical MRF acquisition. However, since $\bcF_u\bS$ operates along the spatial dimension while $\bPhi$ acts along the temporal dimension, these operators commute and can be applied in either order~\cite{tamir2017}. Grouping the operators as $\bPhi(\bcF_u\bS\,\bc)$ applies the Fourier transform to the $K_g$ coefficient images rather than to the $T$ time frames, reducing the cost to $CK_g$ transforms per iteration and making subspace reconstruction computationally efficient.

\subsection{Effect of Off-resonance on Subspace Dimensionality}
\label{sec:offres}

In bSSFP sequences, transverse magnetization is retained across repetitions, causing the phase accrued from off-resonance within each TR to propagate into subsequent excitations and influence the signal recursion. The signal evolution therefore depends on off-resonance in addition to the tissue parameters, requiring the extension of the dictionary to include $B_0$ as an additional dimension,
\begin{equation}
\bD=
\begin{bmatrix}
\bD_{f_1}\\
\vdots\\
\bD_{f_{N_{B_0}}}
\end{bmatrix}
\in
\C^{N_{T_1}N_{T_2}N_{B_0}\times T},
\label{eq:stacked_dict}
\end{equation}
where each sub-dictionary $\bD_{f_i}\in\C^{N_{T_1}N_{T_2}\times T}$ comprises tissue atoms simulated at a specific off-resonance frequency $f_i$.

Off-resonance induces a phase accrual that increases linearly over time. From a spectral perspective, this phase modulation corresponds to a temporal shift in the signal evolution. As a result, a subspace that accurately represents the fingerprints at one off-resonance frequency does not accurately represent those at another. Therefore, as the range of represented $B_0$ expands, the global subspace must encompass a broader family of temporally shifted evolutions, which in turn increases the dimensionality of the required basis.

This increase is further amplified near the spectral nulls of the bSSFP sequence. In a conventional $0$--$\pi$ phase-cycled protocol, these nulls manifest near odd multiples of $1/(2\,\mathrm{TR})$. Around these frequencies, the bSSFP signal exhibits strong oscillatory behavior, causing more rapid variations among adjacent $B_0$ fingerprints and further increasing the subspace dimensionality required to accurately represent the dictionary~\cite{asslander2017pssfp}.

Accordingly, the sub-dictionaries $\bD_{f_i}$ occupy distinct, albeit overlapping, regions within the global temporal signal space. Representing these sub-dictionaries across the full $B_0$ range requires substantially more basis functions than representing an individual sub-dictionary $\bD_{f_i}$. For instance, to retain 99\% of the energy of a single-$B_0$ dictionary block within our bSSFP dictionary, the global subspace requires 4.7--12.6 times more basis functions than the subspace obtained directly from the SVD of that single-$B_0$ dictionary block (Supporting Figure~\ref{fig:supp_basis_compare}). This motivates a spatially adaptive representation that is tailored to the off-resonance conditions encountered at each spatial location.

%==================================================================== Methods ==
\section{Methods}

\subsection{Spatially Varying Low-Rank Subspace}
\label{sec:svlr}
We propose a spatially varying subspace model that constrains each voxel to a low-rank subspace matched to its local off-resonance frequency, given by a $B_0$ map. By allowing the subspace basis to vary across space, the model retains the representational capacity needed throughout the imaging volume while keeping the local rank low.

To construct this model, the dictionary is first projected onto the global basis $\bPhi$ from \eqref{eq:subspace_model}, giving $\tilde{\bD}=\bD\bPhi\in\C^{N_{T_1}N_{T_2}N_{B_0}\times K_g}$. These vectors in global coordinates link all the local subspace bases. We then apply an SVD to each off-resonance block $\tilde{\bD}_{f_i}\in\C^{N_{T_1}N_{T_2}\times K_g}$, yielding a local basis $\bPsi_{f_i}\in\C^{K_g\times K_l(f_i)}$ with $K_l(f_i)\ll K_g$. A signal evolution at off-resonance $f_i$ is then represented as $\bPhi\bPsi_{f_i}\balpha$, where $\balpha\in\C^{K_l(f_i)}$ contains the local coefficients and $\bPsi_{f_i}$ maps them into the global coordinate system.

Given an approximate $B_0$ map $f(\br)$, which was self-estimated via dictionary matching from an initial global subspace reconstruction, each voxel is assigned the local basis corresponding to its off-resonance value. This defines the spatially varying operator
\begin{equation}
\big(\bPsi\balpha\big)(\br)=\bPsi_{f(\br)}\,\balpha(\br),
\label{eq:sv_operator}
\end{equation}
which acts voxel-wise and is thus block diagonal in space, mapping the local coefficients $\balpha$, with $K_l(f(\br))$ coefficients at voxel $\br$, into global-coordinate coefficient images $\bPsi\balpha\in\C^{K_g\times S}$. The reconstruction then becomes
\begin{equation}
\argmin{\balpha}\ \tfrac{1}{2}\Fnorm{\bcF_u\bS\,\bPhi\,\bPsi\balpha-\by}^2+\lambda\cR(\bPsi\balpha).
\label{eq:local_recon}
\end{equation}
The number of unknowns is reduced from $K_gS$ to $\sum_{\br}K_l(f(\br))$, while the spatial variation of $\bPsi$ preserves an accurate signal representation over the full off-resonance range of the volume. Because $\bPsi\balpha$ is expressed in the common global coordinates, the operator reordering of conventional subspace reconstruction still applies, so the Fourier operator acts on $K_g$ coefficient images rather than on $T$ time frames. The spatially varying model therefore retains a comparable per-iteration cost, with the added operation consisting of a voxel-wise $K_g\times K_l(f(\br))$ basis transformation.

In practice, each local basis is constructed from a finite off-resonance window centered at $f_i$, rather than from a single $B_0$ value, to accommodate $B_0$ map uncertainty and intra-voxel frequency dispersion from local field variation and tissue compartment-dependent frequency shifts~\cite{asslander2017pssfp,duyn2014myelin}. In our implementation, the window contains the estimated $B_0$ value and its $\pm10$~Hz neighborhood at each voxel, preserving over 99.9\% of the global subspace energy within each window. By allowing the local rank to vary spatially, the model uses only as many basis functions as the local off-resonance requires at each voxel. Hence, the low-rank constraint is as tight as possible everywhere, rather than set by the largest local subspace, which occurs near the bSSFP nulls (and is still below $K_g$).

\subsubsection{LLR Regularization in Common Global Coordinates}
\label{sec:llr}
The spatially varying subspace model inherently provides voxel-wise regularization by confining the signal evolution at each voxel to a low-dimensional subspace. At high acceleration, however, additional spatial regularization is beneficial. Locally low-rank (LLR) regularization is a commonly used regularizer that uses spatial correlation by enforcing low rank on Casorati matrices, formed from the subspace coefficient vectors within small spatial patches~\cite{tamir2017,trzasko2011llr,zhang2015llr}, typically implemented via singular-value thresholding (SVT)~\cite{cai2010svt}.

LLR implicitly assumes that all coefficient vectors within a given local patch are expressed in a common basis. In the spatially varying model, however, each local coefficient vector is defined relative to its own local basis, which may differ in orientation and dimension across voxels. Therefore, they cannot be directly stacked into a Casorati matrix for SVT. To address this, we use the shared global subspace: the local coefficients are first transformed into global coordinates, LLR is applied in this shared space, and the result is mapped back to the local bases,
\begin{equation}
\prox_{\lambda\cR}(\balpha)\approx\bPsi^{\mathrm H}\,\mathrm{SVT}_{\lambda}\!\left(\bPsi\balpha\right).
\label{eq:llr_map}
\end{equation}
Here, the global subspace acts as a shared interface through which spatial regularization can be deployed without increasing the dimensionality of the optimization variables.

\subsection{Sequence and Data Acquisition}
\begin{figure*}[p]
\centering
\includegraphics[width=0.95\textwidth]{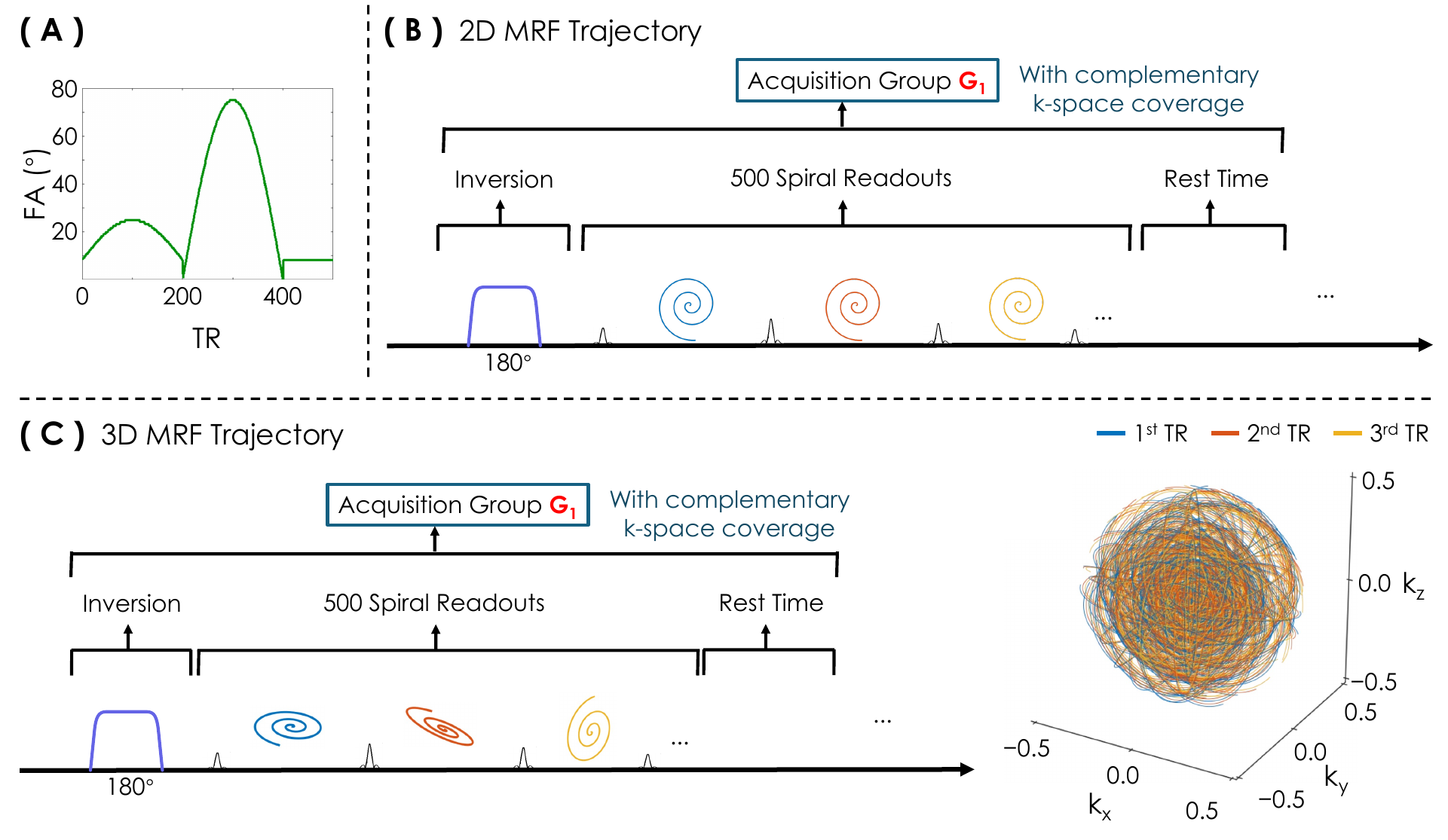}
\caption{Inversion-prepared balanced steady-state free precession (bSSFP) magnetic resonance fingerprinting (MRF) acquisition protocol. (A) illustrates the variable flip-angle (FA) schedule over 500 repetition times (TRs), shared by both the 2D and 3D protocols. (B) depicts the 2D acquisition group $G_1$, consisting of an inversion pulse followed by 500 spiral readouts, and a subsequent recovery interval. Successive acquisition groups introduce complementary in-plane rotational encoding. (C) presents the 3D acquisition strategy employing a TGA shuffling spiral-projection-imaging trajectory. The trajectories from the first three TRs illustrate the complementary coverage of 3D k-space.}
\label{fig:seq}
\end{figure*}

The 500-TR variable FA train from~\cite{cao2022spi} was adopted for both 2D (TE/TR = 4.3/15~ms) and 3D (1.6/12~ms) inversion-prepared bSSFP-MRF sequences (Figure~\ref{fig:seq}A). Corresponding MRF dictionaries were independently generated using an extended phase graph (EPG)-based signal simulator~\cite{weigel2015epg,lee2019autodiff}. The parameter grids were $T_1=[10\!:\!20\!:\!3000]$~ms, $T_2=[2\!:\!2\!:\!200]$, $[200\!:\!20\!:\!1000]$, and $[1000\!:\!50\!:\!2000]$~ms, and $B_0=[-50\!:\!1\!:\!50]$~Hz. Dictionary entries with $T_1<T_2$ were excluded.

For the 2D protocol, a variable-density spiral scheme was employed for complementary k-space sampling at each TR. Specifically, a single spiral arm was fully sampled near the k-space center and progressively undersampled toward the edge, with a maximum local undersampling factor of 48. The field of view (FOV) was $220\times220$~mm$^2$, with an in-plane $1.2\times1.2$~mm$^2$ resolution and a 5-mm slice-thickness (Figure~\ref{fig:seq}B). 24 acquisition groups were acquired as the baseline, defined as an acceleration factor of $R=1$ for the 2D protocol, resulting in a total scan time of 3~min 29~s.

For the 3D protocol, a TGA shuffling spiral-projection-imaging scheme was deployed across TRs and acquisition groups~\cite{cao2022spi}. The FOV was $220\times220\times220$~mm$^3$, with 1.2-mm isotropic resolution (Figure~\ref{fig:seq}C). 72 acquisition groups were acquired as the baseline, defined as $R=1$ for the 3D protocol ($T_{\mathrm{acq}} = 9\,\mathrm{min}\;13\,\mathrm{s}$).

\subsection{Reconstruction and Parameter Estimation}
To choose the global rank $K_g$, we evaluated the truncation error of the global subspace model. \textit{In vivo} 2D data at $R=1$ were reconstructed at a reduced $2\times2$~mm$^2$ in-plane resolution, so that noise would not mask truncation errors, using global subspaces of ranks 30, 25, 20, and 15. A time-domain reconstruction of each TR with conjugate-gradient SENSE (CG-SENSE)~\cite{pruessmann2001cgsense}, which involves no subspace truncation, served as the reference.

Both simulation and \textit{in vivo} experiments utilized a fast iterative shrinkage-thresholding (FISTA) proximal-gradient algorithm with LLR regularization for image reconstruction~\cite{beck2009fista}. In the spatially varying subspace reconstruction, each LLR update incorporated the global-coordinate mapping as specified in \eqref{eq:llr_map}.

Quantitative parameter maps were subsequently estimated through dictionary matching. For both global and spatially varying subspace reconstructions, matching was performed in the global subspace coordinates, i.e., for the spatially varying subspace reconstruction, the spatially varying subspace coefficients were mapped into global coordinates before dictionary matching.

For both reconstruction configurations, the LLR threshold and the number of iterations were optimized to minimize the mean absolute error (MAE) within the parenchymal region (voxels with $T_1\leq1000$~ms and $T_2\leq150$~ms) relative to the corresponding reference $T_1$ and $T_2$ maps, while avoiding spatial over-smoothing.

\subsection{Numerical Simulation}
A 3D digital brain phantom from~\cite{cao2025mrf055} was used for controlled validation against known $T_1$ and $T_2$ maps. Synthetic data were generated following the 3D protocol, with measured coil sensitivity maps and $B_0$ maps. Complex Gaussian noise was added to the synthesized k-space data. Global and spatially varying subspace reconstructions were compared using 72/36/24 acquisition groups, indicated by $R=1/2/3$, respectively.

\subsection{\textit{In vivo} Experiments}
\textit{In vivo} experiments were performed on a 0.55~T system (MAGNETOM Free.Max, Siemens Healthineers)~\cite{campbellwashburn2019lowfield} using a 10-channel head receive coil. 4 healthy adult volunteers participated in the study with approval from the institutional review board and provided written informed consent. Multi-channel MRF data were noise-prewhitened and coil compressed down to 4~\cite{huang2008cc}. Coil sensitivity maps were estimated using ESPIRiT~\cite{uecker2014espirit}.

For the 2D experiment, the 24 acquisition-group data were retrospectively undersampled to 8, 6, 4 and 3 acquisition groups, corresponding to $R=3$, 4, 6 and 8, respectively. In the 3D experiment, the 72 acquisition-group data were retrospectively undersampled to 36 and 18 groups, defined as $R=2$, 4, respectively.

Comparisons between global and spatially varying subspace coefficient images were performed after mapping both reconstructions to a common global coordinate system. Additionally, $T_1$ relaxation time distributions within representative gray-matter (GM) and white-matter (WM) regions of interest were analyzed to evaluate the accuracy of parameter estimates.

%==================================================================== Results ==
\section{Results}
\label{sec:results}

\subsection{Global Basis Selection and Subspace Dimensionality}
\begin{figure*}[p]
\centering
\includegraphics[width=0.95\textwidth]{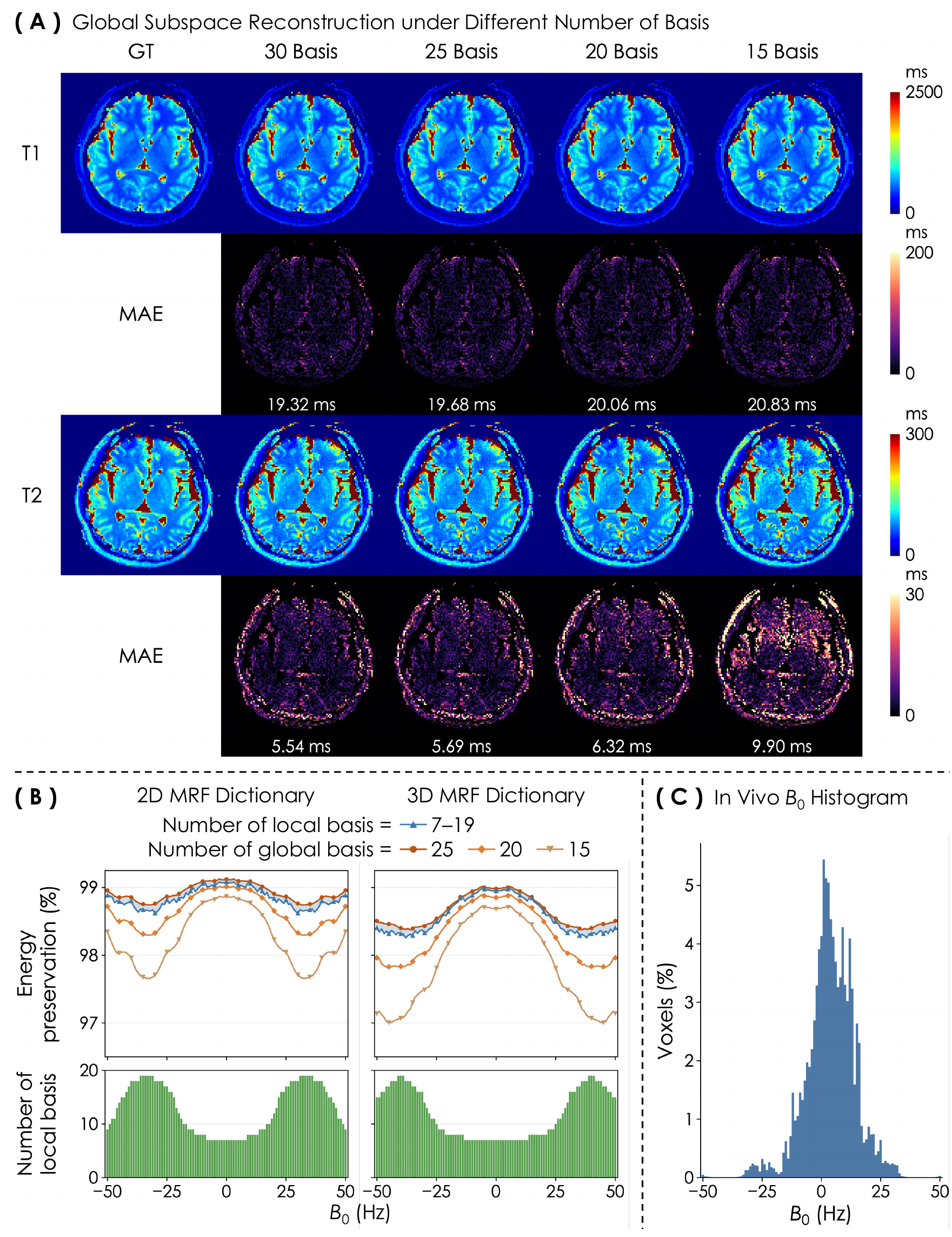}
\caption{Global subspace basis selection and dictionary analysis. (A) $T_1$ and $T_2$ maps from the 2D data at $R=1$, at a reduced $2\times2$~mm$^2$ in-plane resolution, reconstructed with global subspaces of 30, 25, 20 and 15 basis functions and compared with the time-domain CG-SENSE reconstruction as ground truth (GT). (B) Top: fraction of the energy of each $B_0$-specific dictionary (fingerprints within $\pm10$~Hz of a given $B_0$) preserved by global subspaces of 25, 20 and 15 basis functions and by the spatially varying subspace derived from $K_g=25$. Bottom: number of local basis functions $K_l$ needed to retain 99.9\% of the global subspace energy for each $B_0$. (C) Distribution of whole-brain $B_0$ values in one \textit{in vivo} subject. 96.7\% of voxels lie within $\pm25$~Hz, where fewer than 10 local basis functions are required.}
\label{fig:dict}
\end{figure*}

In the 2D reduced-resolution experiment evaluating appropriate global rank $K_g$ (Figure~\ref{fig:dict}A), the $T_1$ MAEs varied little when the global basis size was reduced from 30 to 15 (19.32--20.83~ms). The $T_2$ MAEs remained close to the 30-basis result for 25 and 20 basis functions, but increased from 5.54 to 9.90~ms with 15, indicating a truncation error. Given the similar TRs and identical FA train of the 2D and 3D protocols, $K_g=25$ was used for both.

Figure~\ref{fig:dict}B evaluates the energy preservation at each $B_0$ for both global and spatially varying subspace dictionary, where each $B_0$-specific dictionary comprises the fingerprints within $\pm10$~Hz of that $B_0$ value. Throughout the $B_0$ range, the spatially varying subspace retains nearly the same amount of energy as the global subspace with $K_g=25$, while employing far fewer basis functions. The required local rank depends strongly on off-resonance frequency, varying from 7 to 19 in both protocols. It peaks near the bSSFP nulling frequencies, 33.3~Hz for the 2D protocol (TR~=~15~ms) and 41.7~Hz for the 3D protocol (TR~=~12~ms), where the signal evolution varies most rapidly with off-resonance, resulting in the most diverse fingerprints within the window.

From an example \textit{in vivo} 3D dataset, most brain voxels (${\sim}96.7$\%) exhibited off-resonance frequencies within $\pm25$~Hz (Figure~\ref{fig:dict}C), a range in which fewer than 10 local basis functions suffice, compared with 25 for the global subspace. For most voxels, the spatially varying model therefore reduces the number of unknowns by more than half, which is expected to substantially improve the conditioning of the reconstruction.

\subsection{2D Undersampled Reconstruction}
\begin{figure*}[p]
\centering
\includegraphics[width=0.95\textwidth]{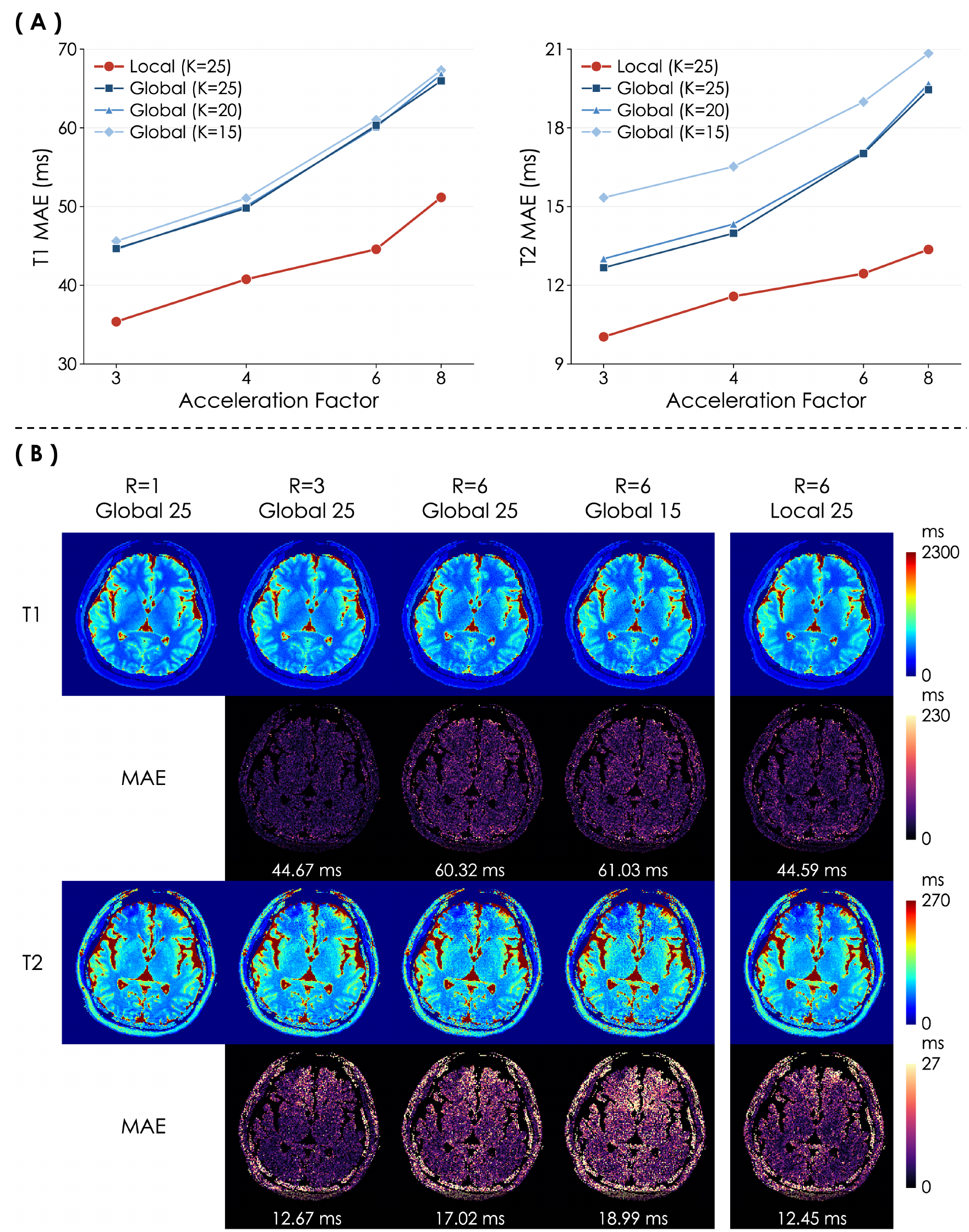}
\caption{\textit{In vivo} 2D reconstruction results. (A) Parenchymal $T_1$ and $T_2$ MAEs versus acceleration factor for the spatially varying subspace and for global subspaces with 25, 20 and 15 basis functions. (B) $T_1$ and $T_2$ maps from LLR-regularized reconstructions with the global subspace ($K_g=25$) at $R=3$, and with the global ($K_g=25$ and 15) and spatially varying subspaces at $R=6$. ``Local 25'' denotes the spatially varying subspace derived from $K_g=25$, with a local rank $K_l$ of 7--19 depending on the estimated $B_0$ at each voxel. The global subspace reconstruction ($K_g=25$) at $R=1$ serves as the reference. }
\label{fig:basis2d}
\end{figure*}

Figure~\ref{fig:basis2d}A shows that the spatially varying subspace reconstruction yielded lower $T_1$ and $T_2$ MAEs than the global subspace reconstruction at all 2D acceleration factors. Specifically, at $R=6$ ($T_{\mathrm{acq}} \sim 48\,\mathrm{s}$), its MAEs closely matched those of the global subspace reconstruction at $R=3$ ($T_{\mathrm{acq}} \sim 80\,\mathrm{s}$) and were noticeably lower than those of the global subspace reconstruction at $R=6$ (Figure~\ref{fig:basis2d}B). Reducing the global rank to 15 did not reproduce this improvement because, while it reduces the number of unknowns, it also introduces truncation errors.

\subsection{3D Undersampled Reconstruction}
\begin{figure*}[p]
\centering
\includegraphics[width=0.95\textwidth]{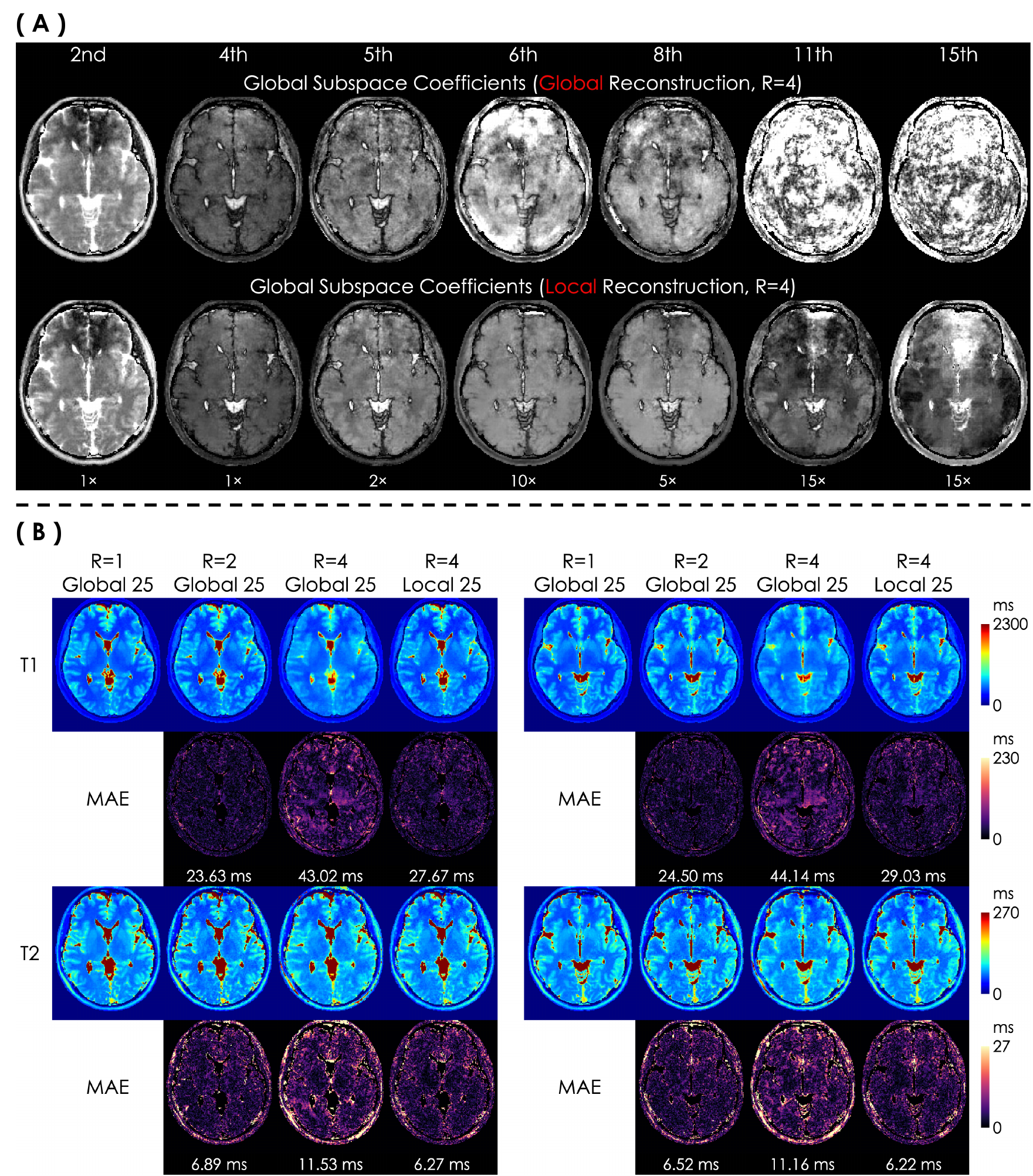}
\caption{\textit{In vivo} 3D reconstruction results. (A) Representative coefficient images at $R=4$ from the global (top) and spatially varying (bottom) subspace reconstructions, mapped to the common 25-dimensional global coordinates, with each voxel's coefficient vector normalized to unit $\ell_2$ norm. Coefficients 2, 4, 5, 6, 8, 11 and 15 are shown, with the display scaling factor indicated below each column. (B) $T_1$ and $T_2$ maps from the global subspace reconstructions at $R=2$ and 4 and the spatially varying subspace reconstruction at $R=4$, for two representative slices, with absolute-error maps and MAEs relative to the global subspace reconstruction at $R=1$.}
\label{fig:coeff3d}
\end{figure*}

Figure~\ref{fig:coeff3d}A compares representative coefficient maps at $R=4$ in the common 25-dimensional global coordinates. Lower-order coefficients were similar for the two reconstructions, but the higher-order coefficients of the global subspace reconstruction were increasingly dominated by incoherent aliasing and noise, whereas the coefficients from the spatially varying reconstruction retained coherent anatomical structures.

Relative to the $R=1$ reference ($T_{\mathrm{acq}} \sim 9\,\mathrm{min}$), the spatially varying subspace reconstruction at $R=4$ yielded lower $T_1$ and $T_2$ errors than the global subspace reconstruction at the same acceleration factor, comparable to those of the global subspace reconstruction at $R=2$ (Figure~\ref{fig:coeff3d}B). Across subjects, it reduced the mean whole-brain $T_1$ and $T_2$ MAEs at $R=4$ by 26.2\% and 35.8\%, respectively.

 In addition, 3D numerical phantom simulations showed MAE reductions of 19--27\% for $T_1$ and 15--20\% for $T_2$ at $R=2$ and 3 (Supporting Figures~\ref{fig:phantom_sim} and \ref{fig:phantom_sim_r2_orientations}).

\subsubsection{Signal Evolution and Tissue Quantitative Analysis}
\begin{figure*}[p]
\centering
\includegraphics[width=0.95\textwidth]{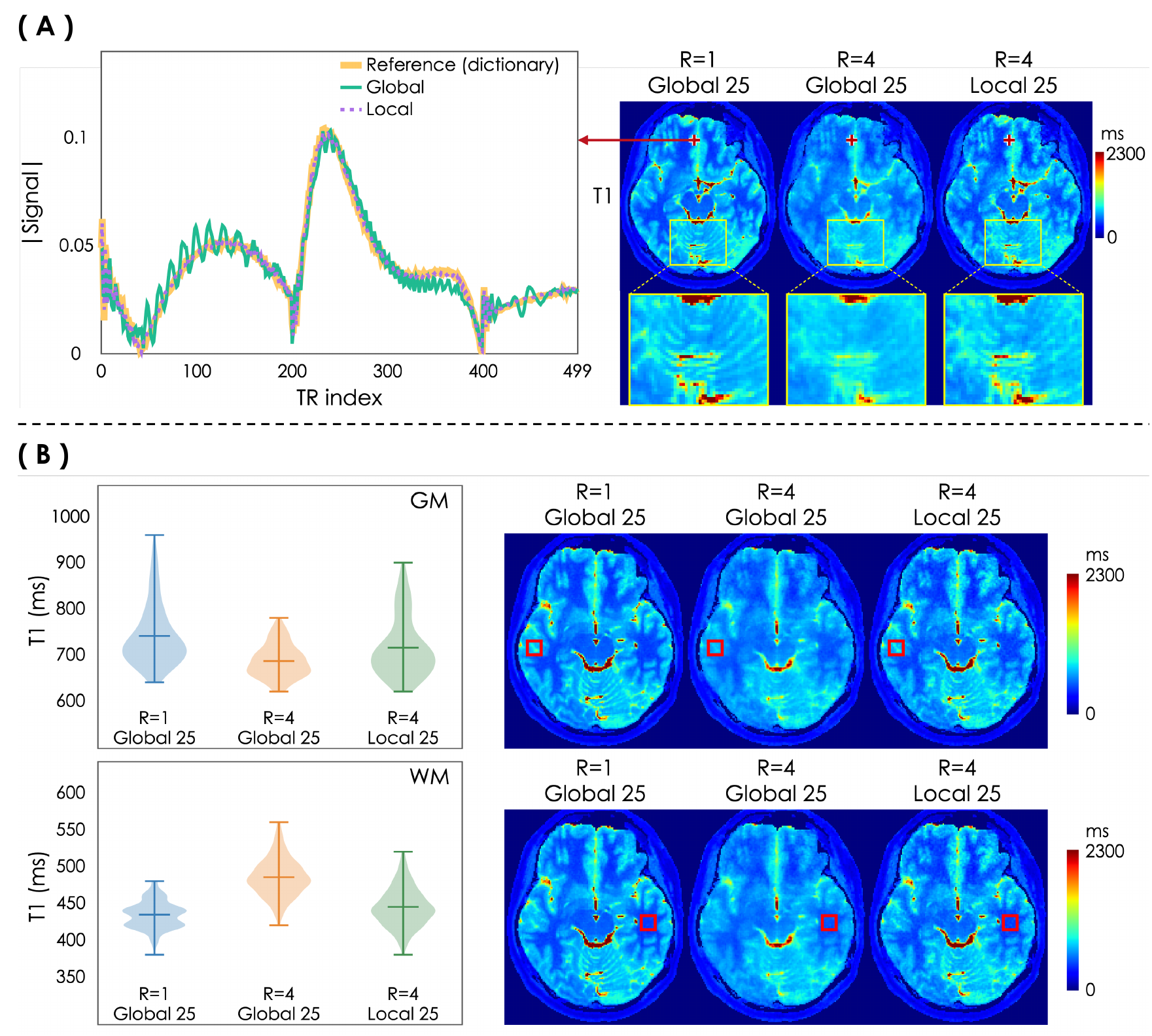}
\caption{\textit{In vivo} 3D $T_1$ comparison at $R=4$. (A) $T_1$ maps with magnified regions from the global subspace reconstruction at $R=1$ (reference) and the global and spatially varying subspace reconstructions at $R=4$. The plot shows the magnitude signal evolution at a representative voxel (red cross), together with the dictionary fingerprint matching the reference parameters. (B) $T_1$ distributions in representative gray matter (GM) and white matter (WM) regions (red boxes). The spatially varying subspace reconstruction agrees more closely with the $R=1$ reference than the global subspace reconstruction.}
\label{fig:t2_3d}
\end{figure*}

Figure~\ref{fig:t2_3d}A shows the signal evolution at a representative voxel. The global subspace reconstruction exhibited oscillatory deviations from the reference dictionary fingerprint, whereas the spatially varying reconstruction closely followed it. The magnified $T_1$ maps likewise showed sharper anatomical details with the spatially varying reconstruction. In representative GM and WM regions (Figure~\ref{fig:t2_3d}B), the spatially varying reconstruction yielded $T_1$ values closer to the $R=1$ reference than the global subspace reconstruction.

%================================================================= Discussion ==
\section{Discussion}

The proposed spatially varying subspace model uses $B_0$ information to assign each voxel a lower-rank temporal subspace, reducing the rank from 25 for the global subspace to 7--19 per voxel and thereby improving the conditioning of undersampled reconstruction. In numerical phantom simulations, this reduced $T_1$ and $T_2$ errors across all tested acceleration factors. \textit{In vivo}, the spatially varying subspace reconstruction matched the accuracy of the global subspace reconstruction at about half its $T_{\mathrm{acq}}$ in both 2D and 3D.

Lowering the global rank did not reproduce this improvement because it has two opposing effects: it improves the conditioning, but it also introduces truncation errors. The spatially varying model instead reduces the number of unknowns at each voxel while keeping the expressive capacity of the local subspace within each off-resonance window, so the signal remains accurately represented throughout the volume. The local subspaces also make the LLR regularization more effective. Since each voxel's coefficients are confined to its local subspace, the model reduces the degrees of freedom available to accommodate noise. This may improve the separation between signal- and noise-dominated singular values in the patch-wise Casorati matrices, allowing SVT to suppress noise more effectively, as suggested by the cleaner higher-order coefficient images in Figure~\ref{fig:coeff3d}A.

Each voxel was assigned a $\pm10$~Hz $B_0$ window rather than a single off-resonance value, to accommodate $B_0$ estimation errors and intra-voxel frequency dispersion from local field variations and compartment-dependent frequency shifts. The window width sets a trade-off. A wider window is more robust to $B_0$ errors but requires more local basis functions, whereas a narrower window gives a lower rank but is more sensitive to $B_0$ errors. The $\pm10$~Hz window used here substantially reduced the rank relative to the global subspace over most of the measured $B_0$ range, while being wide enough to cover typical $B_0$ errors and frequency dispersion at the target 0.55~T.

One of the limitations of this method is its dependence on the accuracy of the $B_0$ estimate. If a voxel's signal contains substantial off-resonance components outside its assigned window, the local subspace cannot represent them, which causes model mismatch. This dependence could be reduced by adapting the window width to the local confidence in the $B_0$ map. This would particularly benefit frequencies near the bSSFP nulls, where the local subspace rank increases rapidly as the window width expands. In addition, the 2D dictionary used here did not include slice-profile or $B_1^+$ corrections, which may bias the estimated relaxation parameters~\cite{ma2017sliceprofile}.

Although LLR was used here, the spatially varying model is not tied to this choice and could be combined with other spatial priors, such as structured low-rank or learned regularization~\cite{haldar2016ploraks,urman2026unroll}, which may provide further gains at higher acceleration. In addition, the SVD basis used here maximizes signal-energy preservation rather than parameter-estimation efficiency, and bases designed for a lower Cram\'er--Rao bound~\cite{mao2025crb} may allow further rank reduction. More generally, the framework should be applicable to other high-dimensional forward models with spatially varying signal behavior, such as heterogeneous-RF-field MRF~\cite{cloos2016mrf,urman2024mrf2} and diffusion MRF~\cite{cao2024dtimrf}.

%================================================================= Conclusion ==
\section{Conclusion}

We proposed a $B_0$-informed spatially varying subspace reconstruction for bSSFP MRF at 0.55~T. By restricting each voxel to a local subspace matched to its off-resonance, the method reduces the number of unknowns while accurately representing the signal throughout the imaging volume. In both simulations and \textit{in vivo} experiments, the method improved undersampled reconstruction, yielding more accurate $T_1$ and $T_2$ maps than conventional global subspace reconstruction.

%TC:ignore  (figures, back matter, and references excluded from body count)
%==================================================================== Figures ==

% Supplimentary material figures
\setcounter{figure}{0}
\renewcommand{\thefigure}{S\arabic{figure}}
\makeatletter
\@ifundefined{theHfigure}{}{\renewcommand{\theHfigure}{S\arabic{figure}}}
\makeatother

\begin{figure*}[p]
\centering
\includegraphics[width=0.95\textwidth]{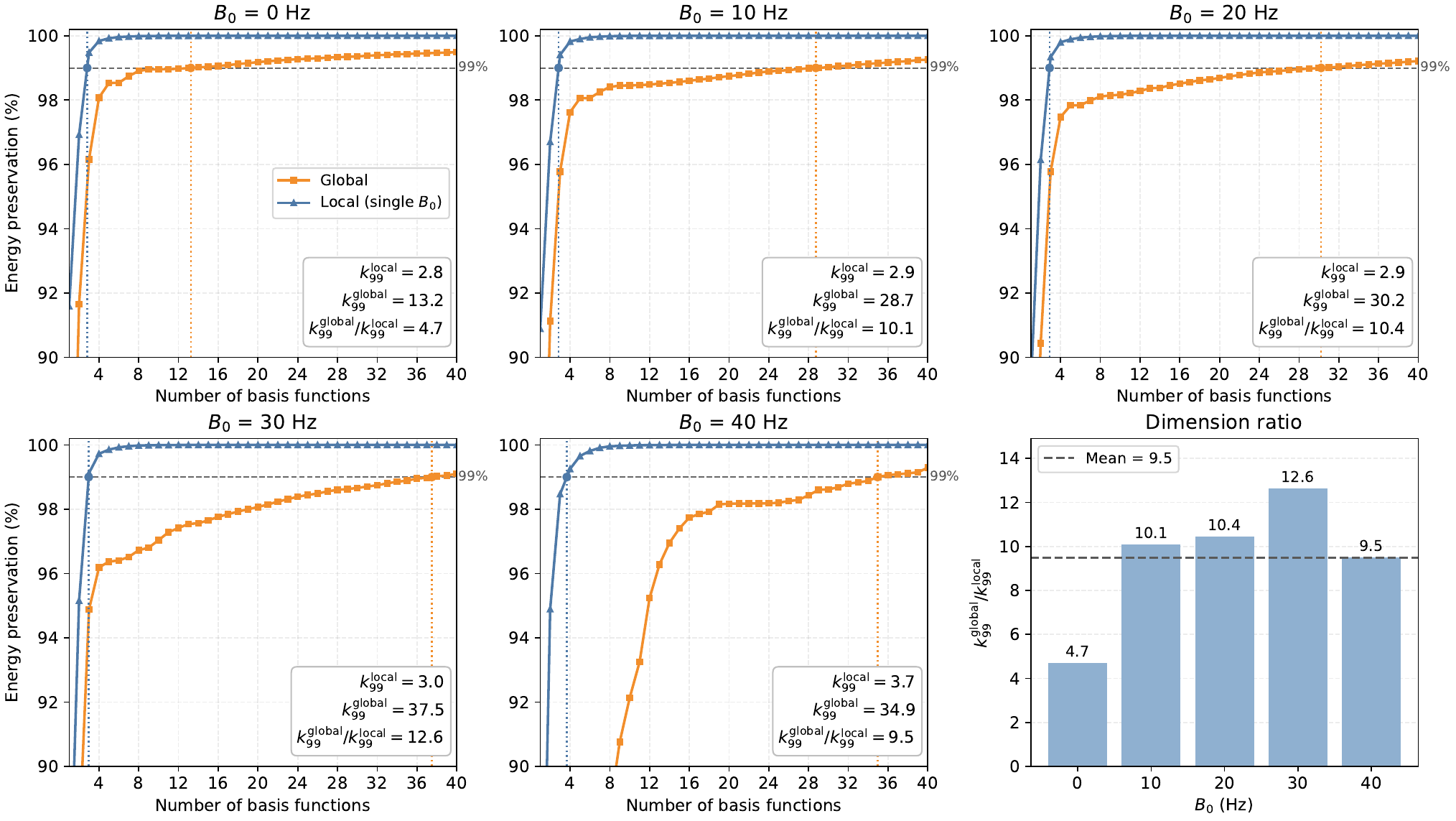}
\caption{~A single-$B_0$ subspace requires substantially fewer basis functions than the global subspace to achieve equivalent signal energy preservation. This figure depicts energy preservation as a function of the number of retained basis functions for the 3D bSSFP MRF dictionary, characterized by spectral nulls near $\pm 42$~Hz.
The first five panels correspond to representative off-resonance frequencies of $B_0 = 0$, 10, 20, 30, and 40~Hz.
For each $B_0$ frequency, the local curve (blue) indicates the fraction of the total energy within the corresponding single-$B_0$ dictionary block $\mathbf{D}_{B_0}$ captured by its first $k$ SVD basis functions.
The global curve (orange) represents the fraction of the same total energy captured by the first $k$ basis functions of the global subspace basis $\boldsymbol{\Phi}$. Only dictionary entries satisfying $T_1\geq T_2$ were included in the analysis.
The horizontal dashed line indicates 99\% energy preservation, while vertical dotted lines denote the effective basis dimensions, $k_{99}^{\mathrm{local}}$ and $k_{99}^{\mathrm{global}}$, determined via linear interpolation.
The lower-right panel summarizes the ratio $k_{99}^{\mathrm{global}}/k_{99}^{\mathrm{local}}$ across the sampled off-resonance frequencies.
Results indicate that the global subspace representation requires $4.7$--$12.6\times$ more basis functions than the corresponding single-$B_0$ subspace to preserve 99\% of the same signal energy, with a mean ratio of approximately $9.5$.
These results demonstrate the substantially lower intrinsic dimensionality of the signal manifold when off-resonance is locally constrained.}
\label{fig:supp_basis_compare}
\end{figure*}

\begin{figure*}[p]
\centering
\includegraphics[width=0.95\textwidth]{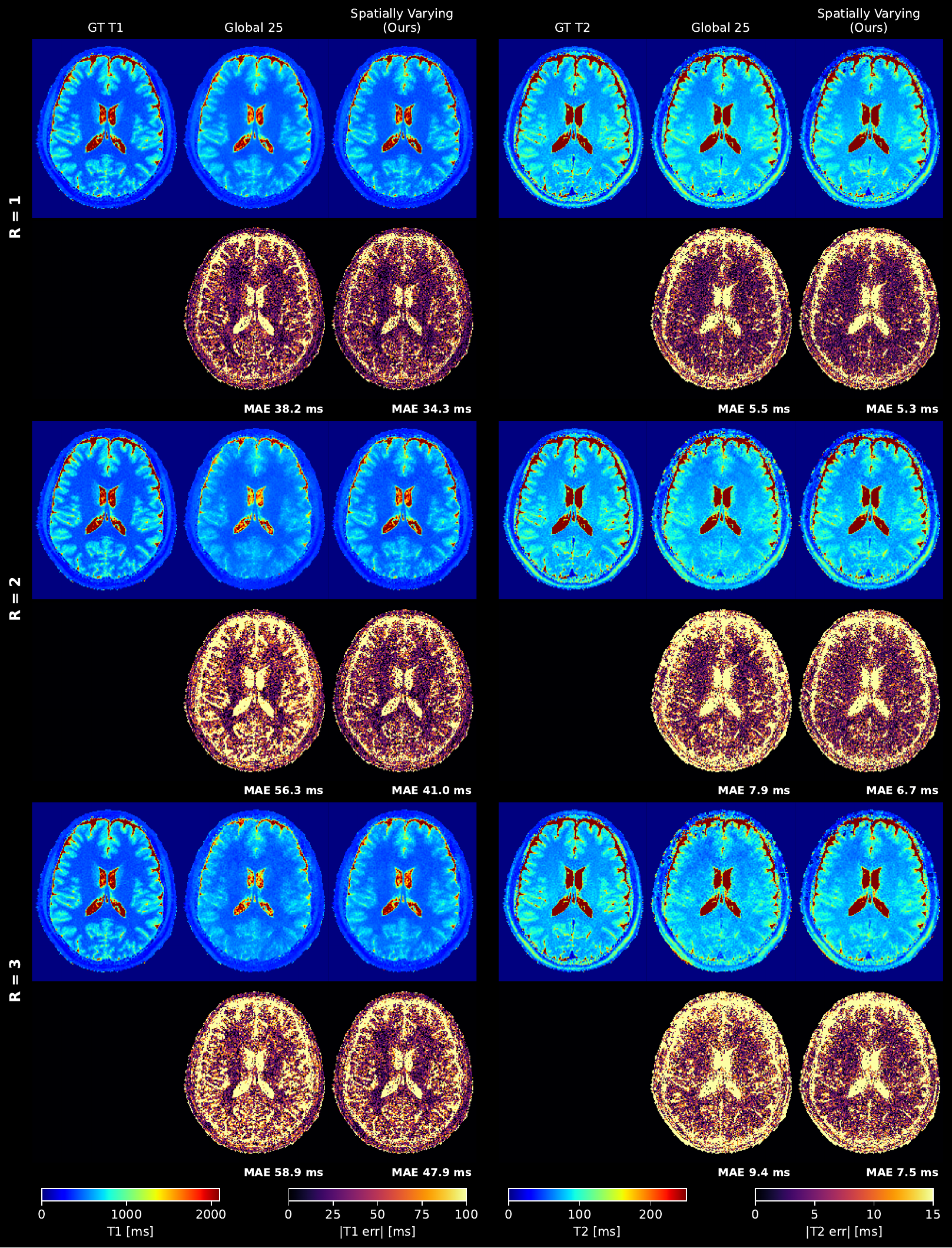}
\caption{~Numerical phantom comparison across acceleration factors. This figure presents global and spatially varying subspace reconstructions of a realistic 3D brain phantom, simulated using a 0.55~T bSSFP MRF acquisition. Rows correspond to $R=1$, $R=2$, and $R=3$. For each acceleration factor, $T_1$ and $T_2$ maps are shown for the ground truth (GT), global subspace reconstruction ($K_g=25$), and spatially varying subspace reconstruction, accompanied by corresponding absolute-error maps.}
\label{fig:phantom_sim}
\end{figure*}

\begin{figure*}[p]
\centering
\includegraphics[width=0.95\textwidth]{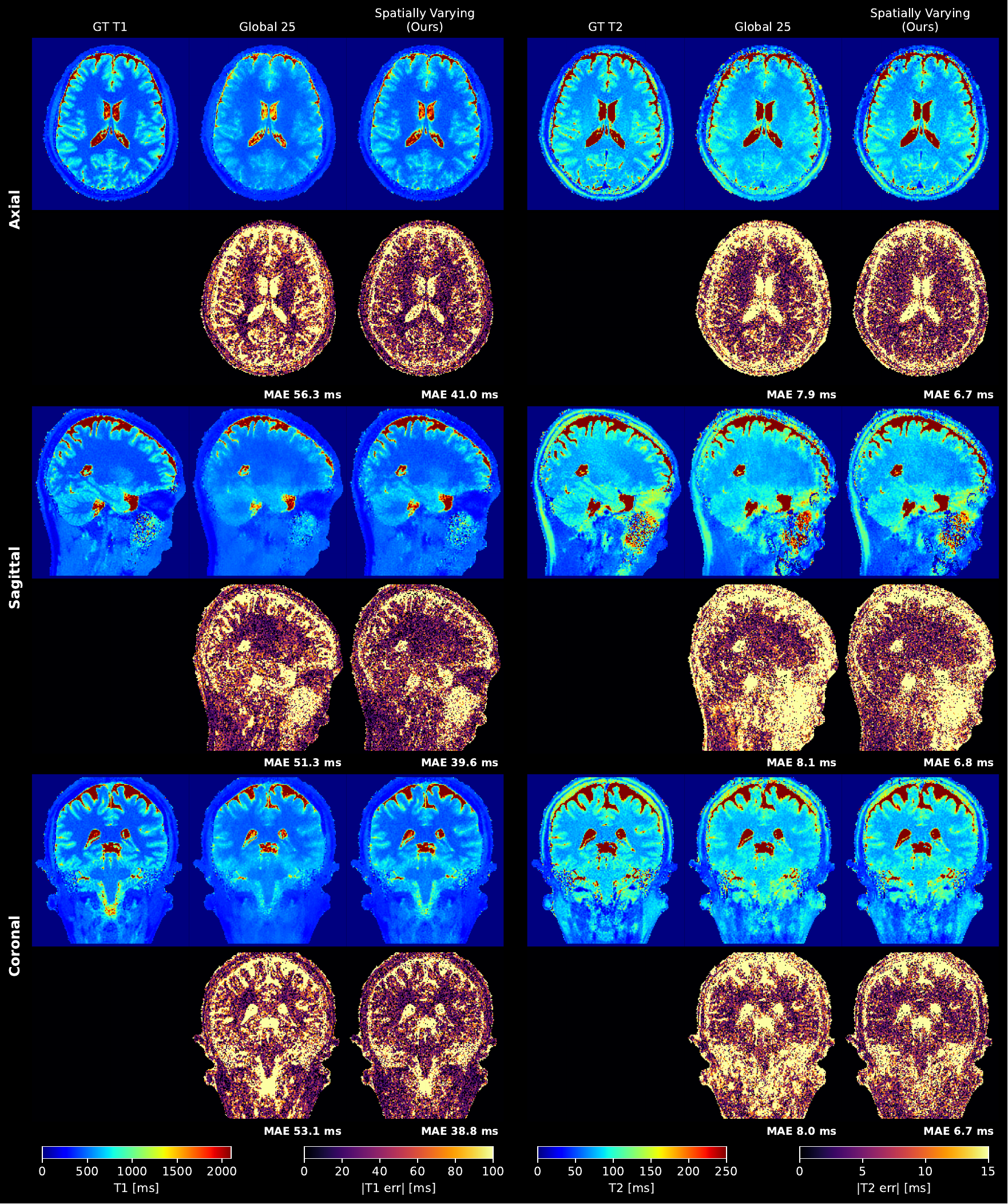}
\caption{~Numerical phantom comparison across orientations at $R=2$. Ground-truth (GT), global subspace ($K_g=25$), and spatially varying subspace $T_1$ and $T_2$ maps reconstructed at $R=2$ are displayed in axial, sagittal, and coronal planes. Corresponding absolute-error maps are provided below the global and spatially varying reconstructions.}
\label{fig:phantom_sim_r2_orientations}
\end{figure*}

%============================================================== Bibliography ==  
\bibliography{references}     
%TC:endignore

\end{document}